\documentclass{IEEEtran}
\usepackage{amsmath,amssymb,amsfonts,mathrsfs,bm,mathtools}
\usepackage{graphicx,cite,booktabs,tabularx,array}
\usepackage{algorithm,algorithmic}

\usepackage{tikz}
\usetikzlibrary{
arrows.meta,
positioning,
shapes.geometric,
calc,
decorations.pathreplacing,
fit
}

\newtheorem{theorem}{Theorem}
\newtheorem{proposition}{Proposition}
\newtheorem{lemma}{Lemma}
\newtheorem{corollary}{Corollary}
\newtheorem{definition}{Definition}
\newtheorem{assume}{Assumption}

\newcommand{\rank}{\operatorname{rank}}

\selectfont
\usepackage{hyperref}
\hypersetup{colorlinks=true,linkcolor=black,citecolor=black,urlcolor=black}

\begin{document}
\title{Fault-Tolerant Controllability of Matrix-Weighted Networks Under Interaction-Component Failures}
\author{Jianglin Lan$^{1,*}$, Xianxian Zhao$^{2}$
\thanks{$^1$Jianglin Lan is with the James Watt School of Engineering, University of Glasgow, Glasgow G12 8QQ, U.K. (e-mail: jianglin.lan@glasgow.ac.uk). }
\thanks{$^2$Xianxian Zhao is with AAU Energy, Aalborg University, DK-9220 Aalborg, Denmark (e-mail: xzhao@energy.aau.dk).}
\thanks{$^{*}$Corresponding author: Jianglin Lan }
}

\maketitle
\begin{abstract}
Matrix-weighted networks describe interconnected dynamical agents whose links carry several interacting state channels. A component failure may remove one channel of a matrix-valued edge without deleting the other channels or the underlying edge. This paper investigates fault-tolerant controllability under such interaction-component failures. An admissible fault family induces a collection of matrix-weighted Laplacian systems, for which fixed-realization, generic, and robust controllability notions are distinguished. Fault-dependent input-compatible equitable partitions provide upper bounds on controllable dimensions. Layer-specific distance partitions yield lower bounds under explicit coordinate-decoupling, positive-weight, and input assumptions; a rank-aware algebraic construction covers general interaction matrices. An exact generic destructive-fault characterization identifies minimum fault sets through a hypergraph transversal. Worst-case resilience and finite fault-tolerance margins are formulated, followed by certified rank-loss intervals, recovery, and greedy screening. The bounds and algorithms identify which interaction channels are influential and distinguish guaranteed recovery from heuristic selection. Converter-interfaced power networks serve as application examples, illustrating the effects of partial channel failures and selective restoration.
\end{abstract}


\section{Introduction}
\IEEEPARstart{M}{atrix}-weighted networks provide a general
framework for interconnected dynamical systems with
multidimensional node states and matrix-valued interactions
\cite{trinh2018matrix,pan2020matrix,
	pan2021matrixconsensus,trinh2026matrix}.
They arise in multi-agent coordination, distributed estimation,
robotic formations, and cyber--physical systems, where each
connection may carry multiple functional channels that can
operate or fail independently. Converter-interfaced power
networks are one example, with frequency- and voltage-related
interactions represented by distinct components of an edge
matrix \cite{peng2019stability}.

Controllability characterizes the state directions that can be
influenced through external inputs. Classical structural
controllability concerns generic parameter realizations
\cite{lin1974structural}, whereas strong structural
controllability requires controllability for every admissible
realization \cite{jiajia2021unifying}.
Graph-theoretic approaches based on constrained matchings
\cite{chapman2013constrained}, equitable partitions
\cite{aguilar2015classes,aguilar2016almost}, distance
partitions \cite{zhang2014bounds,shabbir2019distance,
	yazicioglu2020comparison}, and zero forcing
\cite{monshizadeh2014zero} provide structural insights
without constructing large controllability matrices.
Recent studies have extended controllability analysis to
second-order multi-agent systems under switching topologies
\cite{long2025framework}, target controllability and greedy
optimization \cite{ding2025target}, and matrix-weighted
networks \cite{zhao2026strong}.

Fault tolerance further requires maintaining controllability
despite failures of network interactions or control resources.
Existing studies have addressed node, edge, and actuator
failures, as well as topological perturbations
\cite{rahimian2013failures,mousavi2021perturbations,
	guo2022actuator,zhang2019minimal,abbas2023resilient}.
Related work has investigated the tradeoff between
controllability and network robustness
\cite{abbas2020tradeoff} and resilient control under
communication attacks \cite{resilient2025dos}.
However, these studies do not directly characterize
failures affecting individual components of a matrix-valued
interaction. Such failures may disable selected sensing,
communication, or control channels while preserving others
on the same edge. Treating them as complete edge removals
can therefore overestimate controllability degradation.
Moreover, extending scalar graph-theoretic bounds to
matrix-weighted networks is challenging because independent
interaction matrices need not generate independent
controllable directions.

To address these challenges, this paper develops a
fault-tolerant structural controllability (FT-SC) framework
for matrix-weighted networks under interaction-component
failures. By decomposing matrix-valued edges into distinct
interaction layers, the framework characterizes partial
channel failures, derives controllability bounds under
explicit assumptions, and supports structural resilience
assessment and selective recovery.

The main contributions are summarized as follows:
\begin{enumerate}
	\item A unified interaction-component fault model is
	developed for matrix-weighted networks, capturing partial
	channel failures while incorporating complete edge and
	suitable node failures as special cases.
	
	\item An FT-SC framework and structural resilience metrics
	are established to characterize worst-case controllable
	dimensions and fault-tolerance margins under admissible
	interaction-component failures.
	
	\item Fault-dependent equitable partitions and layer-specific
	distance partitions yield controllability upper and lower
	bounds under appropriate conditions. Rank-aware algebraic
	certificates address general interaction matrices, leading
	to fault-dependent and fault-tolerant Squeeze Theorems
	with explicit validity conditions.
	
	\item Interaction-component criticality measures and
	structural recovery methods are developed to identify
	critical channels and support selective restoration,
	distinguishing certified recovery guarantees from
	heuristic and exact optimization.
\end{enumerate}

The remainder of this paper is organized as follows.
Section~\ref{sec:system model and problem formulation}
presents the network model and problem formulation.
Section~\ref{sec:ftssc_framework} introduces FT-SC and
resilience metrics. Section~\ref{sec:fault_squeeze}
establishes controllability bounds.
Section~\ref{sec:criticality_recovery} develops
criticality analysis and recovery methods.
Section~\ref{sec:numerical_examples} presents case studies, and Section~\ref{sec:conclusion} concludes
the paper.

\section{System Model and Problem Formulation}
\label{sec:system model and problem formulation}

Consider a network of interacting agents, each possessing a $d$-dimensional local state. The influence of one agent on another may involve several local coordinates or feedback channels, and is therefore represented by a matrix-valued edge weight. The network model below is independent of any particular physical application; a designated interpretation of its channels is required only when constructing a specific application model.

Accordingly, consider a directed matrix-weighted graph
$\mathcal G=(\mathcal V,\mathcal E,\mathcal A)$,
where
$\mathcal V=\{v_1,v_2,\ldots,v_n\}$
is the node set,
$\mathcal E\subseteq\mathcal V\times\mathcal V$
is the directed edge set,
and
$\mathcal A=[\mathcal A_{ij}]$
is the matrix-valued adjacency matrix.
Each block
$\mathcal A_{ij}\in\mathbb R^{d\times d}$
represents the multidimensional interaction associated with the directed edge
$(v_j,v_i)$,
where
$d$
is the dimension of the local state vector.
Throughout this paper, the network topology is assumed fixed, whereas the nonzero interaction coefficients may vary while preserving their structural pattern.

The network dynamics are described by
\begin{equation}
\dot x=Lx+Bu,
\label{eq_sys}
\end{equation}
where
$x=[x_1^\top,\cdots,x_n^\top]^\top\in\mathbb R^{nd}$
collects the local state vectors
$x_i\in\mathbb R^d$,
$u\in\mathbb R^{md}$
is the external input,
$B\in\mathbb R^{nd\times md}$
is the input matrix,
and
$
L=D-\mathcal A
$
is the system matrix.
Here,
$D=\operatorname{diag}(D_1,\ldots,D_n)$
is the block degree matrix with
$
D_i=\sum_{j\in\mathcal N_i}\mathcal A_{ij},
$
where
$\mathcal N_i$
denotes the set of in-neighbours of node
$v_i$.

To explicitly distinguish the interaction components carried by each network connection, every matrix-valued edge is decomposed as
\begin{equation}
\mathcal A_{ij}
=
\sum_{k=1}^{q}
w_{ij}^{(k)}E_k,
\label{eq_basis}
\end{equation}
where
$E_k\in\mathbb R^{d\times d}$,
$k=1,\ldots,q$,
are prescribed interaction matrices identifying different coupling channels,
and
$w_{ij}^{(k)}\in\mathbb R$
are the corresponding interaction strengths.

An interaction channel may become unavailable while other components of the same matrix-valued edge remain active. Such partial failures can arise from localized actuator or sensor failures, loss of a communication channel, or disabling of a particular coupling mechanism. This motivates the following component-level fault model.

\begin{definition}\label{defn:eq_fault}
Consider the matrix-weighted edge
$\mathcal A_{ij}$
defined in
\eqref{eq_basis}.
An interaction-component fault is represented by
\begin{equation}
	\mathcal A_{ij}^{f}
	=
	\sum_{k=1}^{q}
	\gamma_{ij}^{(k)}
	w_{ij}^{(k)}
	E_k,
	\label{eq_fault}
\end{equation}
where $\gamma_{ij}^{(k)}\in\{0,1\}$
is the availability indicator of the
$k$th interaction component, with
$1$ and $0$ denoting available and failed, respectively.
\end{definition}

Under this model, only the failed interaction components are removed, whereas the network topology and unaffected interaction channels remain unchanged. Conventional edge and node failures are recovered as special cases, thereby unifying edge, node, and partial interaction failures within a common structural framework.


The interaction-component fault model generates a family of fault-dependent network realizations.
Let
$\mathcal F=\{f_0,f_1,\ldots,f_{N_f}\}$
denote the set of admissible fault scenarios, where
$f_0$
is the nominal network.
Each
$f\in\mathcal F$
specifies the availability indicators
$\gamma_{ij}^{(k)}(f)$
and thereby determines the faulted interaction matrices in
\eqref{eq_fault}.
Accordingly, the interaction matrix associated with
$(v_j,v_i)$
is
\begin{equation}
\mathcal A_{ij}^{f}
=
\sum_{k=1}^{q}
\gamma_{ij}^{(k)}(f)
w_{ij}^{(k)}
E_k.
\label{eq:fault_dependent_edge}
\end{equation}
The corresponding network dynamics become
\begin{equation}\label{eq_fault_system}
\dot x	=	L_fx +	Bu,
\end{equation}
where $L_f = D^{f} - \mathcal A^{f}$, $D^{f} = \operatorname{diag}(D_1^{f},\ldots,D_n^{f})$, and $D_i^{f} = \sum_{j\in\mathcal N_i}\mathcal A_{ij}^{f}$.
Let $\mathcal K=\{(i,j,k):(v_j,v_i)\in\mathcal E,\ w_{ij}^{(k)}\ne0\}$ denote the nominally active \emph{directed} component set. For physical faults, let $\mathscr G=\{G_1,\ldots,G_p\}$ be a partition of $\mathcal K$ into disjoint nonempty groups $G_a$. A group fault disables all directed components in $G_a$; thus a failed group set $Q\subseteq\{1,\ldots,p\}$ induces $S(Q)=\bigcup_{a\in Q}G_a\subseteq\mathcal K$. A directed-component fault has a singleton group, whereas a physical branch--channel fault may jointly disable $(i,j,k)$ and $(j,i,k)$. Fault cardinality and recovery cost are measured in the declared fault units, not interchangeably. For group-based restoration, a failed group is restored as a unit; independent restoration of directed components is a separate intervention model.

For clarity, the fault-dependent rank used below refers to a fixed
realization of the surviving interaction coefficients.  It is a numerical
controllability property, not, by itself, a claim of structural or strong
structural controllability.  When the surviving coefficients are treated as
independent parameters $\vartheta_f$ ranging in a nonempty open set
$\Omega_f$, let $r_f^{\rm gen}=\max_{\vartheta_f\in\Omega_f}
\operatorname{rank}\mathcal C_f(\vartheta_f)$ and
$r_f^{\rm rob}=\min_{\vartheta_f\in\Omega_f}
\operatorname{rank}\mathcal C_f(\vartheta_f)$.
The former is the generic structural rank; the latter is the robust rank.
Throughout, assertions involving $r_f$ are for fixed weights unless the
parameter quantifier is explicitly stated.  The same distinction applies to
all fault-tolerant minima and resilience ratios.

Based on the network dynamics \eqref{eq_fault_system}, this paper aims to
\begin{enumerate}
\item characterize the worst-case controllable dimension under admissible interaction-component faults; (Section~\ref{sec:ftssc_framework})

\item derive graph-theoretic upper and lower bounds on the controllable dimension; (Section~\ref{sec:fault_squeeze})

\item identify critical interaction components affecting structural resilience; (Section~\ref{sec:criticality_recovery})

\item develop a certified structural recovery formulation and greedy screening strategy to restore a prescribed controllability level. (Section~\ref{sec:criticality_recovery})
\end{enumerate}

\section{FT-SC, Resilience and Margin Metrics}
\label{sec:ftssc_framework}

Each admissible interaction-component fault scenario
\(f\in\mathcal F\)
determines a unique fault-dependent structural pattern and therefore a unique
fault-dependent system matrix \(L_f\).
Consequently, both the controllability matrix and the corresponding
controllable subspace become fault dependent.

For a prescribed fault scenario \(f\in\mathcal F\), the controllability matrix associated with \eqref{eq_fault_system} is
\begin{equation}\label{eq:fault_controllability_matrix}
\mathcal C_f = [B ~	L_fB ~ \cdots ~	L_f^{nd-1}B] \in \mathbb R^{nd\times ndm}.
\end{equation}
The corresponding controllable subspace is
\begin{equation}\label{eq:fault_controllable_subspace}
\mathcal W_f
=
\operatorname{im}
(\mathcal C_f)
\subseteq
\mathbb R^{nd},
\end{equation}
whose dimension is
$
r_f = \dim(\mathcal W_f) = \operatorname{rank}(\mathcal C_f),
$
where \(0\le r_f\le nd\).
The quantity
\(r_f\)
represents the controllable dimension preserved under the
fault scenario \(f\).

\begin{definition}\label{def:fault_sc}
Given a fault scenario
\(f\in\mathcal F\),
the matrix-weighted network is said to be
\emph{fault-dependent controllable}
with respect to the input matrix
\(B\) if $r_f = nd$.
\end{definition}

Definition~\ref{def:fault_sc} characterizes controllability under a single fault scenario. The following definition extends it to a family of admissible interaction-component fault scenarios.

\begin{definition}\label{def:ft_sc}
The matrix-weighted network is said to be
\emph{fault-tolerant controllable}
with respect to the admissible fault set
\(\mathcal F\) if $r_f = nd, \forall f\in\mathcal F$,
\end{definition}

Different faults illustrate that different interaction-component faults can have markedly different impacts on network controllability. A fault adjacent to the input may interrupt primary control propagation and significantly reduce the controllable dimension, whereas a downstream fault may have little effect if alternative propagation paths remain available. Therefore, the controllability loss depends not only on the number of failed interaction components but also on their locations within the network. This motivates characterizing the minimum controllable dimension over all admissible fault scenarios.

\begin{definition}\label{def:rft}
The \emph{worst-case controllable dimension}
is  
\begin{equation}\label{eq:rft2}
	r_{\mathrm{FT}} = \min_{f\in\mathcal F} r_f.	
\end{equation}
\end{definition}

Since $0\le r_f\le nd$, the network is fault-tolerant controllable
if and only if $r_{\mathrm{FT}}=nd$; this follows directly from
Definition~\ref{def:rft}.



The quantity
\(r_{\mathrm{FT}}\)
denotes the worst-case controllable dimension, with
\(nd-r_{\mathrm{FT}}\)
representing the maximum controllability loss. To facilitate comparison across different network sizes, the normalized resilience metric is further defined.

\begin{definition}\label{def:resilience_ratio}
The \emph{structural resilience ratio} is defined as
\begin{equation}\label{eq:eta_definition}
	\eta_{\mathrm{FT}} = \frac{r_{\mathrm{FT}}}{nd},
\end{equation}
where $nd$ is the dimension of the complete network state.
\end{definition}

Since $0\le r_{\mathrm{FT}}\le nd$,
the resilience ratio satisfies
$0\le\eta_{\mathrm{FT}}\le1$.
Specifically,
\begin{itemize}
\item
$\eta_{\mathrm{FT}}=1$:
full controllability is preserved under all admissible fault scenarios;

\item
$0<\eta_{\mathrm{FT}}<1$:
only part of the state space remains controllable under the worst-case fault;

\item
$\eta_{\mathrm{FT}}=0$:
no controllable state direction is guaranteed.
\end{itemize}

By Definition~\ref{def:resilience_ratio}, $\eta_{\mathrm{FT}}=1$
is equivalent to full fixed-realization controllability under every
admissible fault.

The quantities $r_{\mathrm{FT}}$ and $\eta_{\mathrm{FT}}$
measure the worst-case controllable dimension and its normalized resilience, respectively, enabling comparisons across networks of different sizes. However, they do not indicate how many interaction-component failures can be tolerated before full controllability is lost. This motivates the fault tolerance margin defined below.

For $S\subseteq\mathcal K$, let $f(S)$ denote the scenario in which
precisely the nominally active directed components in $S$ are disabled.
The directed-component fault family with budget $s$ is
\begin{equation}\label{eq:Fs_repeat}
\mathcal F_s
=\{f(S):S\subseteq\mathcal K,\ |S|\le s\},
\quad 0\le s\le M.
\end{equation}
Equivalently, $|S|=\sum_{c\in\mathcal K}(1-\gamma_c(f(S)))$;
zero-weight channels are never counted. For physical group faults,
\begin{equation}\label{eq:Fs_group}
\mathcal F_s^{\mathscr G}
=\{f(S(Q)):Q\subseteq\{1,\ldots,p\},\ |Q|\le s\}.
\end{equation}
Here $s$ counts groups, not their constituent directed components.

\begin{definition}\label{def:rhoFT}
Let $M=|\mathcal K|$ be the number of nominally active interaction
components, and suppose the nominal network is controllable. Define
$\kappa_{\mathrm{FT}}=\min\{s\in\{0,\ldots,M\}:
r_{\mathrm{FT}}(\mathcal F_s)<nd\}$, with
$\kappa_{\mathrm{FT}}=M+1$ if the set is empty. The
\emph{interaction-component fault tolerance margin} is
\begin{equation}\label{eq:rhoFT}
\rho_{\mathrm{FT}}=\kappa_{\mathrm{FT}}-1\in\{0,\ldots,M\}.
\end{equation}
For group faults, replace $\mathcal F_s$ by $\mathcal F_s^{\mathscr G}$ and $M$ by $p$ in this definition; denote the resulting margin by $\rho_{\mathrm{FT}}^{\mathscr G}$. If the nominal network is uncontrollable, the margin is left
undefined. Generic and strong structural margins are defined
analogously by replacing $r_f$ with $r_f^{\rm gen}$ or $r_f^{\rm rob}$.
\end{definition}

The quantity
\(\rho_{\mathrm{FT}}\)
denotes the maximum number of simultaneous failures in the declared elementary fault units that preserve FT-SC. Together,
\(r_{\mathrm{FT}}\),
\(\eta_{\mathrm{FT}}\),
and
\(\rho_{\mathrm{FT}}\)
measure the worst-case controllable dimension, normalized structural resilience, and fault tolerance margin, respectively.
The following proposition establishes a monotonicity property of \(r_{\mathrm{FT}}\) and \(\eta_{\mathrm{FT}}\).

If $\mathcal F_a\subseteq\mathcal F_b$, taking minima over nested
fault families immediately yields
\begin{equation}\label{eq:eta_monotonicity}
r_{\mathrm{FT}}(\mathcal F_b)\le r_{\mathrm{FT}}(\mathcal F_a),\quad
\eta_{\mathrm{FT}}(\mathcal F_b)\le\eta_{\mathrm{FT}}(\mathcal F_a).
\end{equation}
In particular, these inequalities hold for
$\mathcal F_s\subseteq\mathcal F_{s+1}$.
Thus, enlarging the admissible fault set cannot increase the guaranteed controllable dimension or structural resilience.

This section formulates FT-SC as a worst-case analysis over admissible interaction-component fault scenarios. Direct computation of
\(r_{\mathrm{FT}}\) is generally intractable because it requires evaluating a combinatorial number of fault scenarios. The next section develops fault-dependent graph partitions that provide computable bounds on
\(r_f\) and \(r_{\mathrm{FT}}\).

The fixed-realization results do not establish strong structural
controllability.  For independent free parameters on a nonempty open
$\Omega_f$, every minor of $\mathcal C_f(\vartheta_f)$ is a polynomial.
Consequently,
\begin{align}\label{eq:generic_rank_test}
r_f^{\rm gen}=\max\big\{t: & \text{some $t$-minor of }
\mathcal C_f(\vartheta_f) \nonumber\\
& \text{ is not identically zero} \big\}.
\end{align}
Indeed, a nonzero polynomial is nonzero on a dense full-measure subset
of the parameter domain.  Strong structural controllability requires
rank $nd$ for \emph{every} admissible parameter realization.  A
full-size minor that never vanishes on $\Omega_f$ is a sufficient
certificate, but a single nonzero sample or a nonzero minor polynomial
is not.  If parameters are shared, the minors must first be expressed
in the independent physical parameters.  This distinction is essential
when interpreting the graph bounds below: a partition constructed for
one realization bounds that realization, whereas a parameter-uniform
partition bounds generic and robust ranks.

\section{Computable Bounds via Graph Partitions}\label{sec:fault_squeeze}
This section derives fault-dependent bounds using equitable and distance partitions.

\subsubsection{Layer Decomposition}
For a prescribed fault scenario
\(f\in\mathcal F\),
the system matrix
\(L_f\)
is completely determined by the surviving interaction components.
To expose the contribution of each physical interaction channel, the
matrix-weighted network is decomposed into a collection of scalar interaction layers.
For each interaction component
\(k\in\{1,\ldots,q\}\),
define the surviving edge set
\begin{equation}
\mathcal E_f^{(k)}
=
\big\{
(v_j,v_i)\in\mathcal E:
\gamma_{ij}^{(k)}(f)=1
\big\},
\label{eq:layer_edge_set}
\end{equation}
and the corresponding layer graph
$
\mathcal G_f^{(k)}
=
(\mathcal V,\mathcal E_f^{(k)}).
$
The scalar weighted adjacency matrix of layer
\(k\)
is
$
W_f^{(k)}
=
\big[
\gamma_{ij}^{(k)}(f)
w_{ij}^{(k)}
\big]_{i,j=1}^{n}
\in
\mathbb R^{n\times n},
$
whose
\((i,j)\)-th entry is nonzero if and only if the
\(k\)-th interaction component associated with edge
\((v_j,v_i)\)
survives the fault.
The corresponding degree matrix is
$
D_f^{(k)}
=
\operatorname{diag}
(
d_{f,1}^{(k)},
\ldots,
d_{f,n}^{(k)}
),
$
where
$
d_{f,i}^{(k)}
=
\sum_{j\in\mathcal N_i}
\gamma_{ij}^{(k)}(f)
w_{ij}^{(k)}.
$
The Laplacian matrix associated with the
\(k\)-th interaction layer is therefore
$
L_f^{(k)}
=
D_f^{(k)}
-
W_f^{(k)}.
$
Consequently, the complete system matrix admits the decomposition
\begin{equation}
L_f
=
\sum_{k=1}^{q}
L_f^{(k)}
\otimes
E_k,
\label{eq:layer_decomposition}
\end{equation}
where
\(\otimes\)
denotes the Kronecker product.
Equation~\eqref{eq:layer_decomposition} decomposes the faulted
network into additive interaction contributions. These contributions
need not be dynamically independent when the matrices $E_k$ mix local
state coordinates.
A complete edge failure removes the corresponding edge from every layer,
whereas an interaction-component fault affects only the corresponding
interaction layer while preserving the remaining physical couplings.
This decomposition forms the basis for the graph-theoretic controllability
analysis developed in the following subsections.

\subsubsection{Generic Destructive-Fault Characterization}
The general matrix decomposition also permits an exact fault-specific
characterization without assuming coordinate decoupling. Let
$\mathcal K$ index independent scalar parameters $\vartheta_c$
that range over a nonempty open set. For a failed set $S\subseteq\mathcal K$,
write $L_S=\sum_{c\notin S}\vartheta_c H_c$, where
$H_{ijk}=[e_i(e_i-e_j)^\top]\otimes E_k$.
Form all full-row-rank minors of the nominal controllability matrix,
expand them into monomials in $\vartheta_c$, and collect like terms.
Let $\mathscr H$ comprise the variable supports of all monomials
with nonzero coefficients in these minors.

\begin{theorem}[Generic destructive component sets]\label{thm:hypergraph}
If the independent surviving parameters have an admissible open domain,
then the system with failed components $S$ is generically controllable
if and only if some $T\in\mathscr H$ satisfies $T\cap S=\varnothing$.
Consequently, when the nominal system is generically controllable,
the smallest destructive component set is a minimum transversal of
$\mathscr H$.
\end{theorem}
\begin{IEEEproof}
A minor of the faulted controllability matrix equals the corresponding
nominal minor after setting $\vartheta_c=0$ for $c\in S$.
After collecting equal monomials, this substitution retains precisely
those terms whose supports avoid $S$. Distinct surviving monomials cannot
cancel identically. At least one full-rank minor is thus a nonzero
polynomial precisely under the stated condition. A nonzero polynomial
is nonzero generically on the admissible open domain, proving both claims.
\end{IEEEproof}
For a disjoint fault-group model, replace $S$ by $S(Q)$ in the theorem. Equivalently, the minimum destructive group cardinality is
\begin{equation}\label{eq:group_transversal}
\min\big\{|Q|:\ S(Q)\cap T\ne\varnothing,\ \forall T\in\mathscr H\big\}.
\end{equation}
It counts failed physical groups, whereas the original transversal counts failed directed components. For a nominally generically controllable network, the corresponding generic fault-tolerance margin is $\rho_{\mathrm{FT}}^{\mathrm{gen},\mathscr G}=\kappa_{\mathrm{FT}}^{\mathrm{gen},\mathscr G}-1$.

This exact generic characterization accommodates non-diagonal $E_k$,
but constructing $\mathscr H$ can be exponential. It does not establish
strong structural controllability, and parameters shared across several
components must be treated separately from the independent-variable model.

\subsubsection{Upper Bounds via Equitable Partitions}
\label{subsec:fd_equitable_partition}
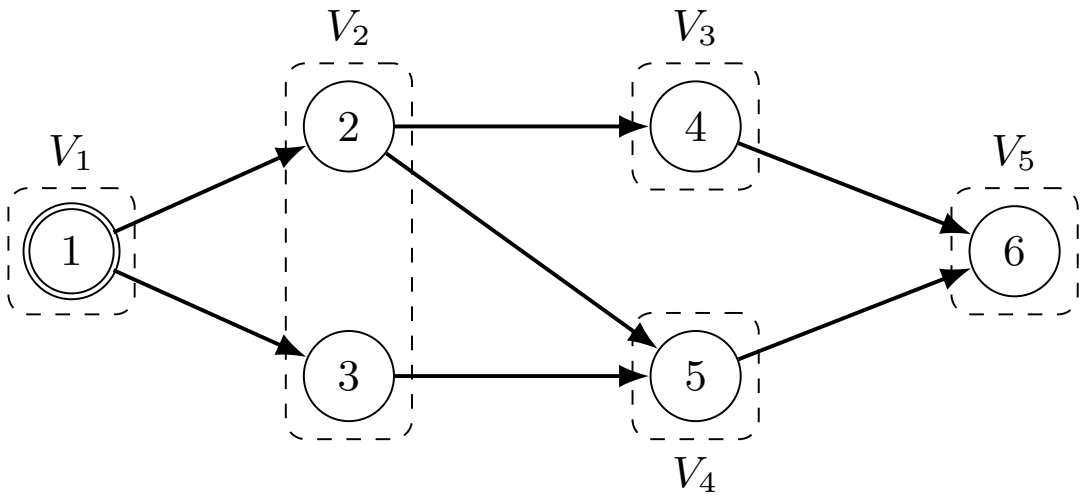
\begin{figure}[t]
	\centering
	\resizebox{0.8\columnwidth}{!}{%
		\begin{tikzpicture}[
			agent/.style={
				circle,
				draw,
				minimum size=6.5mm,
				inner sep=0pt,
				font=\small
			},
			input/.style={
				agent,
				double,
				double distance=0.8pt
			},
			edge/.style={
				-{Latex[length=2.2mm]},
				line width=0.8pt
			},
			cell/.style={
				draw,
				rounded corners,
				dashed,
				inner sep=3.5pt
			},
			textstyle/.style={
				font=\small,
				align=center
			}
			]
			
			\node[input] (n1) at (0,1.5) {$1$};
			
			\node[agent] (n2) at (2.0,2.4) {$2$};
			\node[agent] (n3) at (2.0,0.6) {$3$};
			
			\node[agent] (n4) at (4.5,2.4) {$4$};
			\node[agent] (n5) at (4.5,0.6) {$5$};
			
			\node[agent] (n6) at (6.8,1.5) {$6$};
			
			\draw[edge] (n1)--(n2);
			\draw[edge] (n1)--(n3);
			
			\draw[edge] (n2)--(n4);
			\draw[edge] (n2)--(n5);
			\draw[edge] (n3)--(n5);
			
			\draw[edge] (n4)--(n6);
			\draw[edge] (n5)--(n6);
			
			\node[cell,fit=(n1),
			label={[textstyle]above:\(V_1\)}] {};
			
			\node[cell,fit=(n2)(n3),
			label={[textstyle]above:\(V_2\)}] {};
			
			\node[cell,fit=(n4),
			label={[textstyle]above:\(V_3\)}] {};
			
			\node[cell,fit=(n5),
			label={[textstyle]below:\(V_4\)}] {};
			
			\node[cell,fit=(n6),
			label={[textstyle]above:\(V_5\)}] {};
			
		\end{tikzpicture}%
	}
	\vspace{-2mm}
	\caption{Illustration of a fault-dependent equitable partition. Nodes \(2\)
		and \(3\) receive identical aggregate interactions and belong to the same
		partition cell, whereas nodes \(4\) and \(5\) are separated because their
		incoming interaction patterns differ.}
	\label{fig:concept_ep}
\end{figure}

To derive an upper bound on the controllable dimension, this subsection identifies structural symmetries in the fault-dependent matrix-weighted network. Structurally indistinguishable nodes generally cannot contribute independent controllable directions, motivating the fault-dependent equitable partition (EP) in Definition~\ref{def:fd_ep} (see Fig.~\ref{fig:concept_ep}).

\begin{definition}\label{def:fd_ep}
For a prescribed fault scenario \(f\in\mathcal F\),
a partition $\pi_f =\left\{V_1,V_2,\cdots,V_{s_f}\right\}$
of the node set \(\mathcal V\)
is called a
\emph{fault-dependent equitable partition}
if, for every pair of cells
\(V_a,V_b\in\pi_f\),
there exists a matrix
\(C_{ab}^{f}\in\mathbb R^{d\times d}\)
such that
\begin{equation}
	\sum_{v_j\in V_b}
	\mathcal A_{ij}^{f}
	=
	C_{ab}^{f},
	\qquad
	\forall\,v_i\in V_a.
	\label{eq:fd_equitable}
\end{equation}
\end{definition}

Let
$P_f=[p_1,\ldots,p_{s_f}]\in\{0,1\}^{n\times s_f}$
denote the characteristic matrix of
\(\pi_f\),
where
\(
[P_f]_{ia}=1
\)
if
\(v_i\in V_a\),
and
\(
[P_f]_{ia}=0
\)
otherwise.
Because each node has \(d\) local states, define the lifted characteristic matrix $\overline P_f = P_f\otimes I_d \in \mathbb R^{nd\times s_fd}$.

For controllability analysis, the equitable partition must preserve the input assignment.

\begin{definition}\label{def:input_compatible_ep}
A fault-dependent equitable partition
\(\pi_f\) is input compatible if
$\operatorname{im}(B) \subseteq \operatorname{im}(\overline P_f)$.
\end{definition}

A sufficient construction to ensure input compatibility is to place each input node in a singleton cell. Hereafter, all equitable partitions are assumed input compatible.

The following lemma establishes the invariant-subspace property induced by an
equitable partition.

\begin{lemma}\label{lem:ep_invariant}
For a fault-dependent equitable partition \(\pi_f\), there exists a quotient matrix $L_f^{\pi} \in \mathbb R^{s_fd\times s_fd}$
such that
\begin{equation}
	L_f\overline P_f
	=
	\overline P_f L_f^{\pi}.
	\label{eq:quotient_relation}
\end{equation}
Consequently,
\(\operatorname{im}(\overline P_f)\)
is invariant under
\(L_f\).
\end{lemma}

\begin{IEEEproof}
For every pair of cells
\(V_a,V_b\in\pi_f\),
Definition~\ref{def:fd_ep} guarantees that the aggregate matrix-valued
interaction from \(V_b\) to any node in \(V_a\) is identical. Therefore,
multiplication of a vector that is constant over each partition cell by
\(L_f\) produces another vector with the same cell-wise structure.
Equivalently, every column of
\(L_f\overline P_f\)
belongs to
\(\operatorname{im}(\overline P_f)\).
Hence, there exists a matrix
\(L_f^\pi\)
such that
$
L_f\overline P_f
=
\overline P_fL_f^\pi
$.
\end{IEEEproof}

The quotient relation can also be written as
\begin{equation}
L_f^{\pi}
=
(\overline P_f^\top\overline P_f)^{-1}
\overline P_f^\top
L_f\overline P_f,
\label{eq:quotient_matrix}
\end{equation}
where \(\overline P_f\) has full rank because the cells of
\(\pi_f\) are nonempty.

The invariant subspace in
Lemma~\ref{lem:ep_invariant}
provides an upper bound on the fault-dependent controllable dimension.

\begin{theorem}\label{thm:ep_upper}
For a prescribed fault scenario \(f\in\mathcal F\),
let
\(\pi_f^\star\)
be an input-compatible fault-dependent equitable partition with
\(s_f^\star=|\pi_f^\star|\) cells, and $r_{\mathrm{EP}}(f) = d s_f^\star$.
Then the fault-dependent controllable dimension satisfies
\begin{equation}
	r_f
	\leq
	r_{\mathrm{EP}}(f).
	\label{eq:ep_upper}
\end{equation}
\end{theorem}

\begin{IEEEproof}
Since \(\pi_f^\star\)
is input compatible,
$\operatorname{im}(B) \subseteq \operatorname{im}(\overline P_f^\star).$
By Lemma~\ref{lem:ep_invariant},
\(\operatorname{im}(\overline P_f^\star)\)
is invariant under \(L_f\). Therefore,
$
\operatorname{im}(L_f^\ell B)\subseteq \operatorname{im}
(\overline P_f^\star),
\ell=0,1,\ldots,nd-1.
$
It follows that
$
\operatorname{im}(\mathcal C_f)
\subseteq
\operatorname{im}(\overline P_f^\star).
$
Hence,
\begin{align}
	r_f
	=
	\operatorname{rank}(\mathcal C_f)
	\leq
	\operatorname{rank}(\overline P_f^\star)
	=
	d\,s_f^\star
	=
	r_{\mathrm{EP}}(f),
\end{align}
which proves \eqref{eq:ep_upper}.
\end{IEEEproof}

Theorem~\ref{thm:ep_upper} shows that fault-dependent structural symmetries
limit the controllable dimension and may reduce
\(r_{\mathrm{EP}}(f)\) relative to the nominal case. A partition equitable at one realization certifies only that realization; uniform bounds on generic and robust ranks require the partition to be equitable throughout the admissible parameter domain.

\subsubsection{Lower Bounds via Layer-Specific Distance Partitions}
\label{subsec:fd_ldp}

This subsection introduces a fault-dependent layer-specific
distance partition (LDP), which provides a lower bound on the controllable
dimension by characterizing the
propagation of control influence through the surviving interaction layers.

\begin{definition}\label{def:layer_distance}
Let \(\mathcal U \subseteq \mathcal V\)
denote the set of input nodes.
For every node
\(v_i\in\mathcal V\),
the layer-specific distance associated with interaction layer
\(k\)
under fault scenario
\(f\)
is defined as
\begin{equation}
	d_f^{(k)}(v_i)
	=
	\min_{v_j\in\mathcal U}
	\operatorname{dist}_{\mathcal G_f^{(k)}}
	(v_j,v_i),
	\label{eq:layer_distance}
\end{equation}
where
\(
\operatorname{dist}_{\mathcal G_f^{(k)}}(\cdot,\cdot)
\)
is the shortest directed-path length in
\(
\mathcal G_f^{(k)}.
\)
If no directed path exists,
then $d_f^{(k)}(v_i)=\infty$.
\end{definition}

The layer-specific distances naturally partition the nodes according to the
number of propagation steps required for control influence to reach them
within each interaction layer. 

\begin{definition}\label{def:fd_ldp}
For interaction layer \(k\),
the fault-dependent layer-specific distance partition is
\begin{equation}
	\Pi_f^{(k)}
	=
	\big\{
	D_{f,0}^{(k)},
	D_{f,1}^{(k)},
	\ldots,
	D_{f,\ell_k}^{(k)}
	\big\},
	\label{eq:ldp_partition}
\end{equation}
where
$D_{f,r}^{(k)}=\{v_i\in\mathcal V: d_f^{(k)}(v_i)=r\},$
\(
r=0,1,\ldots,\ell_k,
\)
and
$
\ell_k
=
\max_{v_i:\,d_f^{(k)}(v_i)<\infty}
d_f^{(k)}(v_i)
$
is the largest finite layer distance.
\end{definition}

Each subset
\(
D_{f,r}^{(k)}
\)
contains the nodes that become reachable after exactly
\(r\)
propagation steps in interaction layer
\(k\).
Interaction-component faults may disconnect portions of a layer graph,
thereby increasing the layer distances or rendering some nodes unreachable. 

\begin{assume}\label{ass:layer_separable}
The number of layers equals the local state dimension, $q=d$, and
$E_k=e_ke_k^\top$, $k=1,\ldots,d$. The leader input matrix is
$B=B_U\otimes I_d$, where $B_U=[e_i]_{v_i\in U}$ and $U$ is a nonempty
leader set. Every surviving scalar interaction weight is strictly
positive. Thus the coordinate layers are dynamically decoupled after
permutation of the state coordinates.
\end{assume}
The assumption is more restrictive than linear independence of the
$E_k$; independence alone does not imply independent reachable
state directions. The following result therefore applies directly to
the coordinate-decoupled examples of Section~\ref{sec:numerical_examples}, while general matrix-valued
couplings require the rank-aware certificate described below.

\begin{theorem}\label{thm:ldp_lower}
Under Assumption~\ref{ass:layer_separable}, for every fault scenario
$f\in\mathcal F$ and every admissible positive-weight realization,
\begin{equation}
r_f\ge r_{\mathrm{LDP}}(f), \qquad
r_{\mathrm{LDP}}(f)=\sum_{k=1}^{d}|\Pi_f^{(k)}|,
\label{eq:ldp_lower}
\end{equation}
where $|\Pi_f^{(k)}|$ counts the nonempty finite-distance cells in
layer $k$. The inequality holds uniformly over all positive surviving
weights, and hence also bounds $r_f^{\rm rob}$ from below.
\end{theorem}
\begin{IEEEproof}
Fix layer $k$ and let $h$ be its greatest finite distance from the
leader set $U$. Choose one vertex $v_t$ at each distance
$t=0,\ldots,h$, and set $b=\sum_{v_i\in U}e_i$, which belongs to the
input image of this scalar layer. Since no walk of length less than
$t$ connects a leader to $v_t$, the $v_t$ coordinate of
$(L_f^{(k)})^\ell b$ is zero for $\ell<t$. For $\ell=t$, this
coordinate equals $(-1)^t$ times the sum of products of the positive
weights along all shortest leader-to-$v_t$ directed paths, and is
therefore nonzero. The rows indexed by $v_0,\ldots,v_h$ in the
matrix $[b,L_f^{(k)}b,\ldots,(L_f^{(k)})^h b]$ form a triangular
matrix with nonzero diagonal. Thus the scalar controllable rank is at
least $h+1=|\Pi_f^{(k)}|$. Assumption~\ref{ass:layer_separable}
block-diagonalizes both the state matrix and the coordinate-wise
leader actuation, so the controllable ranks add over $k$.
\end{IEEEproof}

For general interaction matrices $E_k$, a universally valid
standard algebraic rank certificate is obtained from the nested subspaces
$\mathcal W_{f,0}=\operatorname{im}B$ and
$\mathcal W_{f,t+1}=\mathcal W_{f,t}+L_f\mathcal W_{f,t}$.
Induction shows
$\mathcal W_{f,t}=\sum_{\ell=0}^{t}\operatorname{im}(L_f^\ell B)$;
therefore $\dim\mathcal W_{f,t}\le r_f$ and equality holds by
$t=nd-1$. For generic ranks, a symbolically nonzero minor provides a
valid certificate; for robust ranks, the required minor must be
nonzero throughout the admissible parameter set. This construction
accounts for overlaps between the images of non-diagonal layers.

\subsubsection{Fault-Tolerant Squeeze Theorem}
Theorems~\ref{thm:ep_upper} and \ref{thm:ldp_lower} characterize the controllable dimension for a prescribed fault scenario. To extend these results to the worst-case fault, define
\begin{equation}\label{eq:ep_ft}
r_{\mathrm{EP}}^{\mathrm{FT}}
=
\min_{f\in\mathcal F}
r_{\mathrm{EP}}(f),
\quad
r_{\mathrm{LDP}}^{\mathrm{FT}}
=
\min_{f\in\mathcal F}
r_{\mathrm{LDP}}(f).
\end{equation}
Under Assumption~\ref{ass:layer_separable}, the pointwise bounds yield a worst-case Squeeze inequality.

\begin{theorem}\label{thm:ft_squeeze}
Under Assumption~\ref{ass:layer_separable}, the worst-case controllable dimension satisfies
\begin{equation}\label{eq:ft_squeeze}
	r_{\mathrm{LDP}}^{\mathrm{FT}}
	\le
	r_{\mathrm{FT}}
	\le
	r_{\mathrm{EP}}^{\mathrm{FT}}.
\end{equation}
\end{theorem}

\begin{IEEEproof}
Theorems~\ref{thm:ep_upper} and \ref{thm:ldp_lower} imply that
$
r_{\mathrm{LDP}}(f)
\!\le\!
r_f
\!\le\!
r_{\mathrm{EP}}(f),
\forall
f \!\in\! \mathcal F.	
$
Taking the minimum over all admissible fault scenarios gives
$
\min_{f\in\mathcal F}
r_{\mathrm{LDP}}(f)
\le
\min_{f\in\mathcal F}
r_f
\le
\min_{f\in\mathcal F}
r_{\mathrm{EP}}(f).	
$
Applying
\eqref{eq:rft2} and
\eqref{eq:ep_ft} yields \eqref{eq:ft_squeeze}.
\end{IEEEproof}

If
$
r_{\mathrm{LDP}}^{\mathrm{FT}}
=
r_{\mathrm{EP}}^{\mathrm{FT}},
$
then
$
r_{\mathrm{FT}}
=
r_{\mathrm{LDP}}^{\mathrm{FT}}
=
r_{\mathrm{EP}}^{\mathrm{FT}},
$
so the worst-case controllable dimension is determined exactly. These graph-theoretic bounds form the basis for the structural resilience metrics and recovery strategies developed in the next section.

\section{Structural Criticality and Recovery}
\label{sec:criticality_recovery}

This section identifies the interaction
components most critical to network resilience and develops a
structural recovery strategy for restoring a prescribed controllability
level.

\subsection{Interaction-Component Criticality}
The importance of an interaction component can be quantified by the
degradation in the graph-theoretic controllability bounds caused by its
failure.
Recall that $\mathcal K = \{(i,j,k): (v_j,v_i)\in\mathcal E,\; w_{ij}^{(k)}\neq0\}$
denote the set of nominally available interaction components, where
\(c=(i,j,k)\in\mathcal K\) represents interaction layer \(k\) on directed
edge \((v_j,v_i)\).
Let \(f_0\) be the nominal fault-free scenario and \(f_c\) be
the fault obtained by removing only interaction component \(c\),
\begin{equation}
\gamma_{ab}^{(\ell)}(f_c)
=
\begin{cases}
	0,
	&
	(a,b,\ell)=(i,j,k),
	\\
	1,
	&
	\text{otherwise}.
\end{cases}
\label{eq:single_component_fault}
\end{equation}

The controllability impact of interaction-component failures is quantified below.

\begin{definition}\label{def:component_criticality}
The lower-bound and upper-bound criticalities of interaction component
\(c\in\mathcal K\) are defined as
\begin{align}
	\Delta_{\mathrm{LDP}}(c)
	&=
	r_{\mathrm{LDP}}(f_0)
	-
	r_{\mathrm{LDP}}(f_c),
	\label{eq:ldp_component_criticality}
	\\
	\Delta_{\mathrm{EP}}(c)
	&=
	r_{\mathrm{EP}}(f_0)
	-
	r_{\mathrm{EP}}(f_c).
	\label{eq:ep_component_criticality}
\end{align}
The corresponding normalized criticality index is
\begin{equation}
	\kappa(c)
	=
	\alpha
	\frac{\Delta_{\mathrm{LDP}}(c)}{nd}
	+
	(1-\alpha)
	\frac{\Delta_{\mathrm{EP}}(c)}{nd},
	\quad
	0\le\alpha\le1,
	\label{eq:combined_component_criticality}
\end{equation}
where \(\alpha\) is the relative weighting of the bounds.
\end{definition}

\begin{proposition}[Certified component rank-loss interval]\label{prop:lossinterval}
Suppose $\underline r(f)\le r_f\le\overline r(f)$ for the nominal
scenario $f_0$ and a component fault $f_c$. Then
\begin{equation}\label{eq:lossinterval}
\underline r(f_0)-\overline r(f_c)
\le r_{f_0}-r_{f_c}\le
\overline r(f_0)-\underline r(f_c).
\end{equation}
\end{proposition}
\begin{IEEEproof}
Subtract the upper (respectively lower) bound on the faulted rank
from the lower (respectively upper) bound on the nominal rank.
\end{IEEEproof}
A strictly positive left endpoint certifies an actual loss; otherwise
$\kappa(c)$ is only a screening score. Under Assumption~\ref{ass:layer_separable},
use $\underline r=r_{\mathrm{LDP}}$ and
$\overline r=r_{\mathrm{EP}}$.

The quantities $\Delta_{\mathrm{LDP}}(c)$ and $\Delta_{\mathrm{EP}}(c)$ are signed changes in graph-based certificates, not necessarily nonnegative losses. Removing an edge can increase the number of distinct shortest-path distances or break an equitable symmetry. The indices are therefore screening scores, not exact controllability-loss certificates. Their weighted combination provides a heuristic screening ranking;
$\alpha=1$ selects the distance-based score.


The proposed component-level criticality naturally extends to higher-level
network structures through aggregation.

\begin{definition}\label{def:aggregated_criticality}
The criticality of interaction layer \(k\) is defined as
\begin{equation}
	\kappa_{\mathrm{layer}}^{(k)}
	=
	\sum_{(i,j,k)\in\mathcal K}
	\kappa(i,j,k),
	\label{eq:layer_criticality}
\end{equation}
while the criticality of physical edge \((v_j,v_i)\) is
\begin{equation}
	\kappa_{\mathrm{edge}}(i,j)
	=
	\sum_{k:(i,j,k)\in\mathcal K}
	\kappa(i,j,k).
	\label{eq:edge_criticality}
\end{equation}
\end{definition}

These aggregated signed scores summarize layer- and edge-level screening
priorities, but do not certify actual rank loss.
Proposition~\ref{prop:lossinterval} gives a rigorous test when required.


\subsection{Structural Recovery from Faults}

Following a realized fault, recovery may operate on directed components or on prescribed physical groups. We first give the directed-component formulation and then impose group-consistent decisions when the intervention restores a branch--channel as one unit.

Let
$\mathcal K_f^{-} =
\{(i,j,k)\in\mathcal K: \gamma_{ij}^{(k)}(f)=0 \}
$
denote the set of failed interaction components.
For each
\(c\in\mathcal K_f^{-}\),
introduce the binary recovery variable
\begin{equation}
z_c=
\begin{cases}
	1,&\text{component }c\text{ is restored},\\
	0,&\text{otherwise}.
\end{cases}	
\end{equation}
The recovered availability variable is
\begin{equation}
\widehat{\gamma}_{ij}^{(k)}
=
\gamma_{ij}^{(k)}(f)
+
(1-\gamma_{ij}^{(k)}(f))
z_{ij}^{(k)},
\label{eq:post_recovery_availability}
\end{equation}
which gives the recovered interaction matrix
\begin{equation}
\widehat{\mathcal A}_{ij} = \sum_{k=1}^{q}\widehat{\gamma}_{ij}^{(k)}
w_{ij}^{(k)} E_k.
\label{eq:recovered_interaction_matrix}
\end{equation}

Let
\(\widehat f(z)\)
denote the recovered structural scenario generated by the recovery decision
vector \(z\), and let
\(c_c>0\)
denote the restoration cost of interaction component \(c\).
For a prescribed controllability target
\(r_{\mathrm{tar}}\),
the minimum structural recovery problem is formulated as
\begin{subequations}\label{eq:exact_recovery_op}
\begin{align}
	& \min_{\{z_c\}}
	\quad
	\sum_{c\in\mathcal K_f^-}
	c_c z_c,
	\\
	\text{s.t.}\quad
	&
	r_{\widehat f(z)}
	\ge
	r_{\mathrm{tar}},
	\qquad
	z_c\in\{0,1\},
	\quad
	\forall c\in\mathcal K_f^-.
\end{align}
\end{subequations}

For a physical group fault with failed groups $Q_f$, use one decision
$y_a\in\{0,1\}$ and cost $c_a>0$ per group $a\in Q_f$.
Set $z_c=y_a$ for every $c\in G_a$, so that
\begin{equation}\label{eq:group_recovery}
\widehat\gamma_c=\gamma_c(f)+(1-\gamma_c(f))y_a,
~ c\in G_a,~
J_G=\sum_{a\in Q_f}c_a y_a.
\end{equation}
In Problems~\eqref{eq:exact_recovery_op} and
\eqref{eq:ldp_recovery_problem}, group-level recovery substitutes
$J_G$ and the tied decisions~\eqref{eq:group_recovery}; the certified
constraint and its feasibility guarantee are unchanged.
Problem~\eqref{eq:exact_recovery_op} determines the minimum-cost
restoration under the declared intervention units.
Directly solving this problem requires evaluating the
exact controllable dimension for every candidate recovery set, which is
computationally prohibitive for large networks. Under Assumption~\ref{ass:layer_separable}, a conservative graph-based
restriction replaces the exact rank by the LDP lower bound.

For the recovered network
\(\widehat f(z)\),
define
\begin{equation}
r_{\mathrm{LDP}}(\widehat f(z))
=
\sum_{\ell=1}^{d}
|
\pi_{\widehat f(z),\mathrm{LDP}}^{(\ell)}
|.	
\end{equation}
Under Assumption~\ref{ass:layer_separable}, the certified recovery problem is
\begin{subequations}\label{eq:ldp_recovery_problem}
\begin{align}
	& \min_{\{z_c\}}
	\quad
	\sum_{c\in\mathcal K_f^-}
	c_c z_c,
	\\
	\text{s.t.}\quad
	&
	r_{\mathrm{LDP}}(\widehat f(z))
	\ge
	r_{\mathrm{tar}},
	\quad
	z_c\in\{0,1\},
	\quad
	\forall c\in\mathcal K_f^-.
\end{align}
\end{subequations}

Unlike Problem~\eqref{eq:exact_recovery_op}, the constraint in
\eqref{eq:ldp_recovery_problem} depends only on graph partitions and can be
evaluated without constructing controllability matrices.


\begin{proposition}\label{prop:ldp_recovery_guarantee}
If the recovery decision \(z^\star\) from \eqref{eq:ldp_recovery_problem} satisfies
$
r_{\mathrm{LDP}}(\widehat f(z^\star)) \ge
r_{\mathrm{tar}},
$
then the recovered network satisfies
$
r_{\widehat f(z^\star)}
\ge
r_{\mathrm{tar}}.
$
\end{proposition}

\begin{IEEEproof}
By Theorem~\ref{thm:ldp_lower},
$
r_{\mathrm{LDP}}(\widehat f(z^\star))
\le
r_{\widehat f(z^\star)}.
$
Therefore,
$
r_{\widehat f(z^\star)}
\ge
r_{\mathrm{LDP}}
(\widehat f(z^\star))
\ge
r_{\mathrm{tar}},	
$
which proves the result.
\end{IEEEproof}

The proposition shows that the LDP-based formulation is conservative but
guaranteed: any feasible solution of
\eqref{eq:ldp_recovery_problem} restores at least the prescribed
controllability level.


\begin{corollary}\label{cor:recoveryexact}
Under Assumption~\ref{ass:layer_separable}, if
$r_{\mathrm{LDP}}(\widehat f(z))=r_{\widehat f(z)}$
for every candidate recovery decision $z$, Problems
\eqref{eq:ldp_recovery_problem} and \eqref{eq:exact_recovery_op}
have identical feasible sets and minimum costs.
\end{corollary}
\begin{IEEEproof}
The constraints coincide for every decision; thus their feasible sets
and objective minima coincide.
\end{IEEEproof}


\begin{algorithm}[t]
\caption{Greedy Interaction-Component Recovery}
\label{alg:component_recovery}
\begin{algorithmic}[1]
	\REQUIRE
	Fault scenario \(f\), failed component set
	\(\mathcal K_f^{-}\), recovery costs
	\(c_c\), target controllable dimension
	\(r_{\mathrm{tar}}\)
	
	\ENSURE
	Recovered component set \(\mathcal R\)
	
	\STATE
	Initialize
	\(
	\mathcal R\leftarrow\varnothing
	\)
	
	\WHILE{
		$
		r_{\mathrm{LDP}}
		(
		\widehat f(\mathcal R)
		)
		<
		r_{\mathrm{tar}}
		$
	}
	
	\IF{$\mathcal K_f^-\setminus\mathcal R=\varnothing$}
\STATE \textbf{return} No certified recovery found.
\ENDIF
	\FORALL{
		$
		c\in
		\mathcal K_f^{-}
		\setminus
		\mathcal R
		$
	}
	
	\STATE
	Compute the marginal gain
	\[
	g(c)
	=
	r_{\mathrm{LDP}}
	(\widehat f(\mathcal R\cup\{c\}))
	-
	r_{\mathrm{LDP}}
	(\widehat f(\mathcal R)).
	\]
	\ENDFOR
	
	\STATE
	Select
	$
	c^\star
	\in
	\arg\max
	_{c}
	\frac{g(c)}{c_c}.
	$
	\IF{$g(c^\star)\le 0$}
	\STATE
	\textbf{return} Greedy search stalled; invoke exhaustive certified search.
	\ENDIF
	
	\STATE
	Update
	$
	\mathcal R
	\leftarrow
	\mathcal R
	\cup
	\{c^\star\}.
	$
	\ENDWHILE
	
	\STATE
	\textbf{return}
	\(\mathcal R\)
\end{algorithmic}
\end{algorithm}

For a complete certified recovery search, enumerate all
$\mathcal R\subseteq\mathcal K_f^-$, evaluate
$r_{\mathrm{LDP}}(\widehat f(\mathcal R))$, and retain a
minimum-cost subset meeting $r_{\mathrm{tar}}$. This uses at most
$2^{|\mathcal K_f^-|}$ evaluations and solves the certified
problem globally, but may report no certified solution even when the
exact-rank problem is feasible. A complete solution of the latter
requires evaluating its exact rank constraint for every subset.

For a group-level intervention, Algorithm~\ref{alg:component_recovery} is applied with $\mathcal K_f^-$ replaced by $Q_f$, costs $c_a$, and group marginal gains. Algorithm~\ref{alg:component_recovery} greedily restores the failed interaction component that maximizes the increase in the LDP lower bound per unit recovery cost until the prescribed controllability level is achieved or greedy progress stalls. A stalled greedy search is not a proof of infeasibility, because two restorations may be jointly effective even when each has zero immediate gain. Although generally suboptimal for the exact recovery problem, Proposition~\ref{prop:ldp_recovery_guarantee} guarantees that every feasible solution restores the prescribed controllability level.

\section{Case Studies}\label{sec:numerical_examples}
The non-diagonal example illustrates generic destructive faults without coordinate decoupling. The two converter-network examples use diagonal $E_\omega$ and $E_V$, so their graph-only bounds follow from Assumption~\ref{ass:layer_separable}. Their numerical ranks refer to fixed weights, not arbitrary coupled realizations. The RTS-24 Jacobian-derived graph is a surrogate rather than an exact converter linearization.

\subsection{Non-Diagonal Generic-Fault Example}
Consider two nodes with $d=2$, input $B=e_1\otimes I_2$, and a single directed edge $v_1\to v_2$ carrying two independent parameters $a,b$ and non-diagonal interactions
\begin{equation}\label{eq:nondiagonal_example}
E_1=\begin{bmatrix}1&1\\0&0\end{bmatrix},\qquad
E_2=\begin{bmatrix}0&0\\1&-1\end{bmatrix}.
\end{equation}
The edge matrix $A_{21}=aE_1+bE_2$ satisfies $\det A_{21}=-2ab$. Since $B$ actuates both states of node~1, the controllable rank is $r=2+\rank A_{21}$. The full-size controllability minors include a nonzero multiple of $ab$, and all full-size minors vanish if $a=0$ or $b=0$. Hence $\mathscr H=\{\{a,b\}\}$ and Theorem~\ref{thm:hypergraph} gives a minimum destructive fault cardinality of one: loss of either channel reduces the generic rank from four to three. Restoring the failed channel recovers generic controllability. This verifies the general theorem without coordinate decoupling; the LDP bound is not invoked.

\subsection{The Four-Converter Network}
\label{subsec:four_converter_network}

A four-converter network is used to illustrate the fault-dependent Squeeze
Theorem, component-level criticality, and structural recovery. The example
also demonstrates that different interaction components carried by the same
physical edge can have markedly different controllability consequences.

\begin{figure}[t]
	\centering
	\resizebox{\columnwidth}{!}{
		\begin{tikzpicture}[
			x=1cm,
			y=1cm,
			node/.style={
				circle,
				fill=black,
				draw=black,
				minimum size=3mm,
				inner sep=0pt
			},
			edge/.style={
				draw=black,
				line width=1.5pt
			},
			arrow/.style={
				-{Triangle[length=4.5mm,width=2.5mm]},
				draw=black,
				line width=1.5pt
			},
			weight/.style={
				font=\small\itshape,
				fill=white,
				inner sep=1pt
			},
			label/.style={
				font=\large
			},
			title/.style={
				font=\Large
			}
			]
			
			\node[title] at (7.5,6.0) {Frequency-interaction layer};
			
			\node[node] (f1) at (0,5) {};
			\node[node] (f2) at (5,5) {};
			\node[node] (f3) at (10,5) {};
			\node[node] (f4) at (15,5) {};
			
			\node[label,anchor=north west] at ($(f1)+(0.10,-0.02)$) {$C_1$};
			\node[label,anchor=north west] at ($(f2)+(0.10,-0.02)$) {$C_2$};
			\node[label,anchor=north west] at ($(f3)+(0.10,-0.02)$) {$C_3$};
			\node[label,anchor=north west] at ($(f4)+(0.10,-0.02)$) {$C_4$};
			
			\draw[edge] (f1)--(f2);
			\draw[edge] (f2)--(f3);
			\draw[edge] (f3)--(f4);
			
			\draw[arrow] ($(f1)!0.43!(f2)$)--($(f1)!0.52!(f2)$);
			\draw[arrow] ($(f2)!0.43!(f3)$)--($(f2)!0.52!(f3)$);
			\draw[arrow] ($(f3)!0.43!(f4)$)--($(f3)!0.52!(f4)$);
			
			\node[weight,above=2.5mm] at ($(f1)!0.50!(f2)$) {$1.00$};
			\node[weight,above=2.5mm] at ($(f2)!0.50!(f3)$) {$1.20$};
			\node[weight,above=2.5mm] at ($(f3)!0.50!(f4)$) {$1.05$};
			
			\node[title] at (7.5,2.15) {Voltage-interaction layer};
			
			\node[node] (v1) at (0,0.3) {};
			\node[node] (v3) at (7.5,-1.0) {};
			\node[node] (v2) at (15,1.5) {};
			\node[node] (v4) at (15,-1.0) {};
			
			\node[label,anchor=north west] at ($(v1)+(0.10,-0.02)$) {$C_1$};
			\node[label,anchor=north west] at ($(v2)+(0.10,-0.02)$) {$C_2$};
			\node[label,anchor=north west] at ($(v3)+(0.10,-0.02)$) {$C_3$};
			\node[label,anchor=north west] at ($(v4)+(0.10,-0.02)$) {$C_4$};
			
			\draw[edge] (v1)--(v2);
			\draw[edge] (v1)--(v3);
			\draw[edge] (v3)--(v2);
			\draw[edge] (v3)--(v4);
			
			\draw[arrow] ($(v1)!0.47!(v2)$)--($(v1)!0.54!(v2)$);
			\draw[arrow] ($(v1)!0.44!(v3)$)--($(v1)!0.52!(v3)$);
			\draw[arrow] ($(v3)!0.46!(v2)$)--($(v3)!0.54!(v2)$);
			\draw[arrow] ($(v3)!0.45!(v4)$)--($(v3)!0.53!(v4)$);
			
			\node[weight,above=2.5mm] at ($(v1)!0.50!(v2)$) {$0.90$};
			\node[weight,above=2.5mm,rotate=-10] at ($(v1)!0.49!(v3)$) {$1.10$};
			\node[weight,above=2.5mm,rotate=18] at ($(v3)!0.50!(v2)$) {$0.80$};
			\node[weight,above=2.5mm] at ($(v3)!0.50!(v4)$) {$0.75$};
			
		\end{tikzpicture}
	}
	\caption{Frequency- and voltage-interaction layers of the
		four-converter matrix-weighted network.}
	\label{fig:converter_network}
\end{figure}
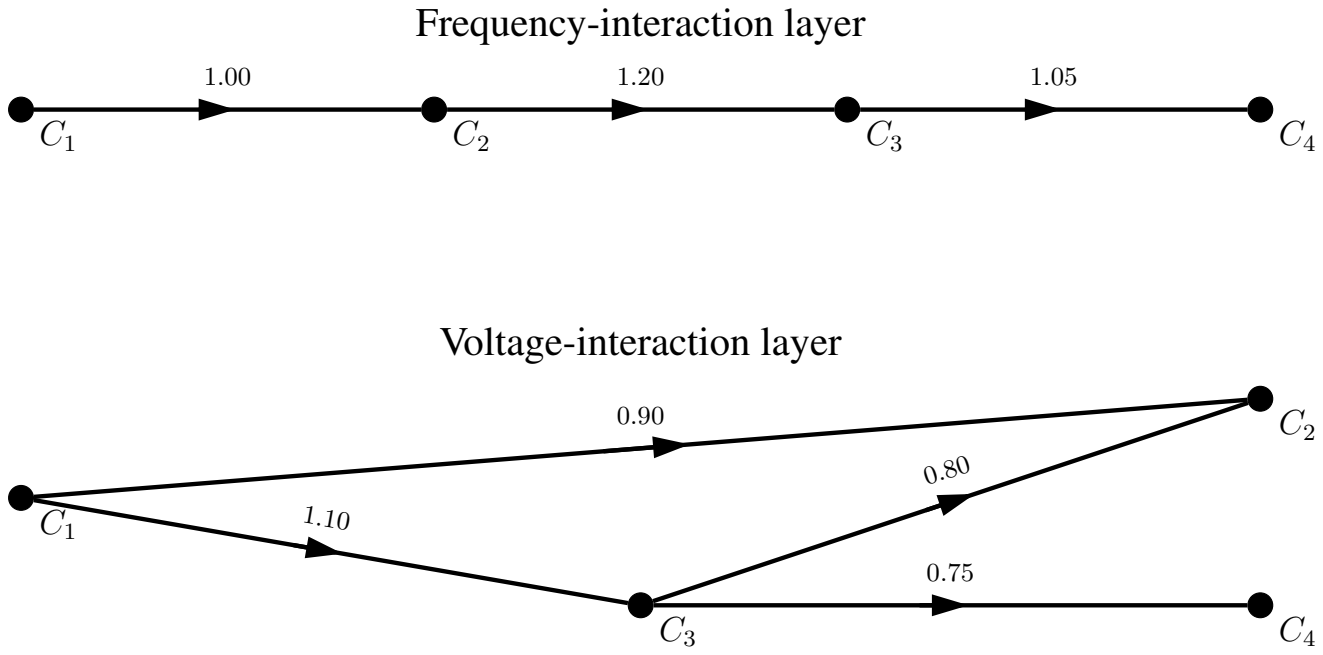

\subsubsection{Network Model}
The four-converter system is represented by the directed matrix-weighted network in
Fig.~\ref{fig:converter_network}. Converter~1 is the input node, while
Converters~2--4 are followers. Each converter is represented by
$x_i = [\Delta\omega_i, ~ \Delta V_i]^\top$, $i\in\{1,2,3,4\}$,
where \(\Delta\omega_i\) and \(\Delta V_i\) are the incremental frequency
and voltage-magnitude states. Hence, \(n=4\), \(d=2\), and \(nd=8\).
The interaction matrix associated with the directed edge
\((v_j,v_i)\) is
\begin{equation}
\mathcal A_{ij}
=
w_{ij}^{(\omega)}E_{\omega}
+
w_{ij}^{(V)}E_V,
\label{eq:converter_interaction_decomposition}
\end{equation}
with the basis matrices
$
E_{\omega} \!\!=\!\!
\begin{bmatrix}
1&0\\
0&0
\end{bmatrix}
$ and
$
E_V
\!\!=\!\!
\begin{bmatrix}
0&0\\
0&1
\end{bmatrix}.
$
These matrices represent frequency-synchronization and
voltage-regulation interactions and satisfy
Assumption~\ref{ass:layer_separable}.

The nominal layer edge sets are
\begin{align}
\mathcal E^{(\omega)}
&=
\{
(v_1,v_2),
(v_2,v_3),
(v_3,v_4)
\},
\label{eq:omega_layer_edges}\\
\mathcal E^{(V)}
&=
\{
(v_1,v_2),
(v_1,v_3),
(v_3,v_2),
(v_3,v_4)
\}.
\label{eq:voltage_layer_edges}
\end{align}
The input matrix is $B=e_1\otimes I_2$,
where \(e_1 = [1 ~ 0 ~ 0 ~ 0]^\top\). Thus,
both states of Converter~1 are directly actuated.

The numerical edge weights shown in Fig.~\ref{fig:converter_network} are used
to evaluate one representative controllability matrix, whereas the LDP and EP
bounds depend on the corresponding fault-dependent graph structure.

\subsubsection{Fault-Dependent Squeeze Bounds}

Under the nominal scenario \(f_0\), the frequency- and voltage-layer
distances from Converter~1 are
$d_{f_0}^{(\omega)} = [0~1~2~3]$ and
$d_{f_0}^{(V)} = [0~1~1~2].$
The corresponding layer-specific distance partitions contain four and three
nonempty cells, respectively, giving
$r_{\mathrm{LDP}}(f_0)=4+3=7$.
The coarsest input-compatible equitable partition contains four singleton
cells, and hence
$
r_{\mathrm{EP}}(f_0)
=
2\times4
=
8.
$
Direct evaluation gives $\operatorname{rank}(\mathcal C_{f_0})=8$,
and therefore
$
7
\leq
r_{f_0}
=
8
\leq
8,
$
which is consistent with Theorem~\ref{thm:ft_squeeze}.

Next, consider the two interaction components carried by edge
\((v_1,v_2)\). The frequency fault \(f_\omega\) is defined by
$\gamma_{21}^{(\omega)}(f_\omega)=0$ and $\gamma_{21}^{(V)}(f_\omega)=1$,
whereas the voltage fault \(f_V\) satisfies 
$\gamma_{21}^{(\omega)}(f_V)=1$ and $\gamma_{21}^{(V)}(f_V)=0$.

Under \(f_\omega\), $d_{f_\omega}^{(\omega)} = [0~\infty~\infty~\infty]$ and $d_{f_\omega}^{(V)} = [0~1~1~2]$, 
which gives $r_{\mathrm{LDP}}(f_\omega)=4$, $r_{\mathrm{EP}}(f_\omega)=8$, and $r_{f_\omega}=5$.

Under \(f_V\), $d_{f_V}^{(\omega)}= [0~1~2~3]$ and $d_{f_V}^{(V)} = [0~2~1~2]$,
and hence $r_{\mathrm{LDP}}(f_V)=7$, $r_{\mathrm{EP}}(f_V)=8$, and $r_{f_V}=8$.

For comparison, complete failure of edge \((v_1,v_2)\) removes both
interaction components and gives $r_{\mathrm{LDP}}(f_e)=4$, $r_{\mathrm{EP}}(f_e)=8$, and $r_{f_e}=5$.
The results in Table~\ref{tab:component_fault_comparison} confirm
$r_{\mathrm{LDP}}(f) \leq r_f \leq r_{\mathrm{EP}}(f)$
for all considered scenarios.

\begin{table}[t]
\centering
\caption{Fault-dependent controllability bounds}
\label{tab:component_fault_comparison}
\begin{tabular}{lccc}
	\hline
	Scenario
	&
	\(r_{\mathrm{LDP}}(f)\)
	&
	\(r_f\)
	&
	\(r_{\mathrm{EP}}(f)\)
	\\
	\hline
	Nominal \(f_0\)             & 7 & 8 & 8\\
	Frequency fault \(f_\omega\)& 4 & 5 & 8\\
	Voltage fault \(f_V\)       & 7 & 8 & 8\\
	Complete edge fault \(f_e\) & 4 & 5 & 8\\
	\hline
\end{tabular}
\end{table}

Although \(f_\omega\) and \(f_V\) affect the same physical edge, their
controllability consequences differ substantially. The frequency fault
disconnects all follower nodes from the input in the frequency layer and
reduces \(r_f\) from eight to five. The voltage fault leaves an alternative
path through Converter~3 and preserves full controllability. Thus, modelling
both component faults as complete edge outages would be unnecessarily
conservative.

\subsubsection{Fault-Tolerant Bounds and Component Criticality}
Let $\mathcal F_1$ be the directed-component fault family in
\eqref{eq:Fs_repeat} with $s=1$, including the nominal case and
all single active-component failures.
Enumeration of \(\mathcal F_1\) gives $r_{\mathrm{LDP}}^{\mathrm{FT}}=4$ and $r_{\mathrm{EP}}^{\mathrm{FT}}=8$.
Therefore,
$
4
\leq
r_{\mathrm{FT}}
\leq
8.
$
The minimum controllable dimension observed over this finite fault set is
$
r_{\mathrm{FT}}
=
\min_{f\in\mathcal F_1}r_f
=
5.
$
Hence, the fault-tolerant Squeeze Theorem is verified as
$
4
\leq
5
\leq
8.
$

Since \(r_{\mathrm{EP}}(f)=8\) for all single-component faults, the
component ranking uses the LDP-based index, corresponding to
\(\alpha=1\):
\begin{equation}
\kappa(c)
=
\frac{
	r_{\mathrm{LDP}}(f_0)
	-
	r_{\mathrm{LDP}}(f_c)
}{8}.
\end{equation}

The criticality results are summarized in
Table~\ref{tab:criticality_ranking}. The frequency component on
\((v_1,v_2)\) is the most critical:
\begin{equation}
\kappa
\left(
\omega:v_1\rightarrow v_2
\right)
=
\frac{7-4}{8}
=
0.375.
\end{equation}

\begin{table}[t]
\centering
\caption{Interaction-component criticality ranking}
\label{tab:criticality_ranking}
\begin{tabular}{clcc}
	\hline
	Rank & Component & \(\Delta_{\mathrm{LDP}}\) & \(\kappa\)\\
	\hline
	1 & \(\omega:v_1\rightarrow v_2\) & 3 & 0.375\\
	2 & \(\omega:v_2\rightarrow v_3\) & 2 & 0.250\\
	3 & \(V:v_1\rightarrow v_3\)       & 1 & 0.125\\
	4 & \(\omega:v_3\rightarrow v_4\) & 1 & 0.125\\
	5 & \(V:v_3\rightarrow v_4\)       & 1 & 0.125\\
	6 & \(V:v_1\rightarrow v_2\)       & 0 & 0\\
	7 & \(V:v_3\rightarrow v_2\)       & 0 & 0\\
	\hline
\end{tabular}
\end{table}

The ranking agrees with the observed controllability degradation: failure of
the most critical component reduces both \(r_{\mathrm{LDP}}\) and \(r_f\) by
three. In contrast, the two zero-criticality voltage components are redundant
with respect to the selected input placement.

\subsubsection{Component-Level Structural Recovery}

Finally, consider the simultaneous failure of both interaction components on
edge \((v_1,v_2)\):
$
\mathcal K_{f_r}^{-}
=
\left\{
\omega:v_1\rightarrow v_2,\;
V:v_1\rightarrow v_2
\right\}.
$
Before recovery, $r_{\mathrm{LDP}}(f_r)=4$, $r_{f_r}=5$, and $r_{\mathrm{EP}}(f_r)=8$.

The target is selected as the nominal LDP bound,
$r_{\mathrm{tar}}=7$.
Under equal unit recovery costs, Algorithm~\ref{alg:component_recovery}
restores
$
c^\star
=
\omega:v_1\rightarrow v_2.
$
This restoration increases the LDP lower bound from four to seven:
$r_{\mathrm{LDP}}(f_r;\{c^\star\}) = 7$,
and recovers full controllability, $r_{\mathrm{rec}}=8$.

\begin{table}[t]
\centering
\caption{Component-level structural recovery}
\label{tab:recovery_comparison}
\begin{tabular}{lccc}
	\hline
	Condition
	&
	Restored components
	&
	Cost
	&
	\(r_{\mathrm{LDP}}\)
	\\
	\hline
	Before recovery
	& None & 0 & 4\\
	Component recovery
	& \(\omega:v_1\rightarrow v_2\) & 1 & 7\\
	Complete edge recovery
	& \(\omega\) and \(V\) & 2 & 7\\
	\hline
\end{tabular}
\end{table}

As shown in Table~\ref{tab:recovery_comparison}, restoring only the frequency component attains the same controllability
target as complete edge restoration at half the cost. This demonstrates the
advantage of recovering individual interaction channels rather than treating
a matrix-weighted edge as an indivisible physical connection.

\subsection{IEEE RTS-24 System}\label{subsec:rts24_selective_recovery}
The IEEE 24-bus Reliability Test System is used to demonstrate
fault-dependent controllability degradation, interaction-component
criticality, and selective structural recovery on a medium-scale network.
The system data are obtained from the MATPOWER
\texttt{case24\_ieee\_rts} model \cite{zimmerman2011matpower}.

\subsubsection{Network Model}
Each bus is represented by
\begin{equation}
x_i
=
[\Delta\omega_i ~ \Delta V_i]^{\top}
\in\mathbb R^2,
\qquad
i\in\{1,\ldots,24\},
\label{eq:rts24_local_state}
\end{equation}
where \(\Delta\omega_i\) and \(\Delta V_i\) are the incremental frequency
and voltage-magnitude states. Hence, \(n=24\), \(d=2\), and \(nd=48\).

The two interaction layers are derived from the full AC power-flow Jacobian
\begin{equation}
J
=
\begin{bmatrix}
	J_{P\theta} & J_{PV}\\
	J_{Q\theta} & J_{QV}
\end{bmatrix},
\label{eq:rts24_full_jacobian}
\end{equation}
where
\(J_{P\theta}=\partial P/\partial\theta\) and
\(J_{QV}=\partial Q/\partial V\).
For a physical branch connecting buses \(v_i\) and \(v_j\), define
\begin{align}
\widehat w_{ij}^{(\omega)}
&=
\max
\left\{
\left|[J_{P\theta}]_{ij}\right|,
\left|[J_{P\theta}]_{ji}\right|
\right\},
\\
\widehat w_{ij}^{(V)}
&=
\max
\left\{
\left|[J_{QV}]_{ij}\right|,
\left|[J_{QV}]_{ji}\right|
\right\}.
\end{align}
Thus, each physical branch--layer pair defines one fault group $G_a$ containing both directed copies of that channel. The RTS-24 study counts and removes these groups, not individual directed components; its 69 single faults are 69 branch--channel group faults.

The coefficients are normalized independently:
\begin{equation}
\overline w_{ij}^{(k)}
=
\frac{
	\widehat w_{ij}^{(k)}
}{
	\displaystyle
	\max_{(v_r,v_s)\in\mathcal E}
	\widehat w_{rs}^{(k)}
},
\qquad
k\in\{\omega,V\},
\end{equation}
and component \(k\) is retained if $\overline w_{ij}^{(k)} \geq \tau_k$.
The resulting interaction is
$
\mathcal A_{ij}
=
\widehat w_{ij}^{(\omega)}E_\omega
+
\widehat w_{ij}^{(V)}E_V,
$
where only the components satisfying
$\overline w_{ij}^{(k)} \geq \tau_k$ are included.
The basis matrices
\[
E_\omega=
\begin{bmatrix}
1&0\\
0&0
\end{bmatrix},
\qquad
E_V=
\begin{bmatrix}
0&0\\
0&1
\end{bmatrix},
\]
identify the active-power/frequency and reactive-power/voltage interaction
channels, respectively. They provide a common basis for decomposing each
matrix-valued edge into independent physical interaction components.

\subsubsection{Configuration Selection}
A two-stage search is used to avoid manually selecting a favorable
configuration. The first stage screens 120 three-input placements and 30
threshold pairs using layer reachability, topology difference, LDP
degradation, and the existence of a nontrivial recovery case. Of the 3600
configurations, 1370 pass the graph-based screening, and the 15 strongest
candidates are retained for rank evaluation.

The selected configuration is $\mathcal V_L = \{v_1,v_2,v_7\}$, $\tau_\omega=0.08$, and $\tau_V=0.05$, 
with $B =[e_1 ~ e_2 ~ e_7] \otimes I_2$,
where $e_j$, $j = 1, 2, 7$, are the $j$-th canonical basis vectors.
The frequency and voltage layers contain 32 and 37 active components,
respectively, and differ on five physical branches. The complete network
therefore contains 69 active branch-layer components.

\subsubsection{Fault-Tolerant Controllability Bounds}
For the nominal network, the frequency and voltage layer-specific distance
partitions contain nine and eight nonempty cells, respectively. Hence,
$
r_{\mathrm{LDP}}(f_0)
=
9+8
=
17.
$
The input-compatible equitable partition contains 24 singleton cells, giving
$
r_{\mathrm{EP}}(f_0)
=
2\times24
=
48.
$
Direct evaluation yields $r_{f_0} = \operatorname{rank}(\mathcal C_{f_0}) = 48$,
and therefore
$
17
=
r_{\mathrm{LDP}}(f_0)
\leq
r_{f_0}
=
48
=
r_{\mathrm{EP}}(f_0),
$
consistent with Theorem~\ref{thm:ft_squeeze}.

Let $\mathcal F_1^{24}=\mathcal F_1^{\mathscr G}$ for the RTS-24 group partition, comprising the nominal network and all 69 single physical branch--channel group faults. Exhaustive evaluation gives $r_{\mathrm{LDP}}^{\mathrm{FT},24} = 10$ and $r_{\mathrm{EP}}^{\mathrm{FT},24} = 48$.
The fault-tolerant Squeeze Theorem therefore yields
\begin{equation}
10 \leq r_{\mathrm{FT}}^{24} \leq 48.
\label{eq:rts24_exact_rft}
\end{equation}
The minimum controllability rank over the same fault family is
$
r_{\mathrm{FT}}^{24}
=
\min_{f\in\mathcal F_1^{24}}
r_f
=
28.
$
Thus,
$
10
\leq
28
\leq
48,
$
which verifies \eqref{eq:rts24_exact_rft}. The corresponding structural resilience
ratio is
$
\eta_{\mathrm{FT}}^{24}
=
\frac{r_{\mathrm{FT}}^{24}}{nd}
=
\frac{28}{48}
=
0.5833.
$
The nominal network is fully controllable, but a single branch--channel group fault can reduce the controllable dimension from 48 to 28. Therefore the fault-tolerance margin for the declared 69-group universe is $\rho_{\mathrm{FT}}^{\mathscr G,24}=0$. The nominal lower-bound gap is $48-17=31$; for the worst-case fault-family minima, the lower-bound deficit is $28-10=18$ and the upper-bound excess is $48-28=20$. These are differences between extrema and are not claimed as per-fault mean errors. Thus nominal controllability does not imply fault-tolerant controllability.

\subsubsection{Interaction-Component Criticality}

The equitable-partition bound remains equal to 48 for every
single branch--channel group fault. Accordingly, the LDP-based criticality index
(\(\alpha=1\)) is used:
\begin{equation}
\kappa(c)
=
\frac{
	r_{\mathrm{LDP}}(f_0)
	-
	r_{\mathrm{LDP}}(f_c)
}{48}.
\end{equation}

Table~\ref{tab:rts24_critical_faults} lists the most critical components.
The frequency interactions on branches \(1\!-\!5\) and \(5\!-\!10\) reduce
the LDP bound from 17 to 10 and are therefore assigned
\begin{equation}
\kappa(c)
=
\frac{17-10}{48}
=
0.1458.
\end{equation}

\begin{table}[t]
\centering
\caption{Most critical RTS-24 interaction components}
\label{tab:rts24_critical_faults}
\begin{tabular}{lccc}
	\hline
	Faulted component
	&
	\(r_{\mathrm{LDP}}(f_c)\)
	&
	\(r_{f_c}\)
	&
	\(\kappa(c)\)
	\\
	\hline
	\(\omega:1\!-\!5\)   & 10 & 28 & 0.1458\\
	\(\omega:5\!-\!10\)  & 10 & 29 & 0.1458\\
	\(\omega:15\!-\!24\) & 16 & 46 & 0.0208\\
	\(\omega:3\!-\!24\)  & 16 & 47 & 0.0208\\
	\hline
\end{tabular}
\end{table}

\begin{table}[t]
	\centering
	\caption{RTS-24 selective recovery results}
	\label{tab:rts24_selective_recovery}
	\begin{tabular}{lc}
		\hline
		Quantity & Result\\
		\hline
		Input buses & \(1,2,7\)\\
		\(\tau_\omega,\tau_V\) & \(0.08,\,0.05\)\\
		Active components & \(32+37=69\)\\
		Nominal \(r_{\mathrm{LDP}},r_f,r_{\mathrm{EP}}\)
		& \(17,48,48\)\\
		\(r_{\mathrm{LDP}}^{\mathrm{FT}},r_{\mathrm{FT}},
		r_{\mathrm{EP}}^{\mathrm{FT}}\)
		& \(10,28,48\)\\
		Failed components
		& \(\omega:1\!-\!5,\;V:1\!-\!5\)\\
		Pre-recovery \(r_{\mathrm{LDP}},r_f\)
		& \(10,28\)\\
		Restored component
		& \(\omega:1\!-\!5\)\\
		Post-recovery \(r_{\mathrm{LDP}},r_f\)
		& \(17,48\)\\
		Selective/complete cost & \(1/2\)\\
		Cost reduction & \(50\%\)\\
		Exact minimum cost \(J^\star\) & 1\\
		\hline
	\end{tabular}
\end{table}

The ranking correctly identifies the components producing the most severe
controllability degradation. Nevertheless, some faults reduce \(r_f\)
without changing \(r_{\mathrm{LDP}}\), reflecting the conservative nature of
the LDP lower bound.

\subsubsection{Selective Component Recovery}
To demonstrate structural recovery, both interaction components on branch
\(1\!-\!5\) are removed:
$
\mathcal K_f^{-}
=
\left\{
c_{\omega,1-5},
c_{V,1-5}
\right\}.
$
Before recovery, $r_{\mathrm{LDP}}(f) = 10$ and $r_f = 28$.
The recovery target is selected as the nominal LDP bound: $r_{\mathrm{tar}} = 17$.
With branch--channel groups as the restoration units and equal unit group costs, the group-constrained version of Algorithm~\ref{alg:component_recovery} selects
$c^\star = c_{\omega,1-5}$.
Restoring this component alone yields $r_{\mathrm{LDP}}(f;\{c^\star\}) = 17$ and $r_{\mathrm{rec}} = 48$.
Thus, the nominal LDP lower bound and controllable dimension are
recovered while the voltage component remains unavailable.

Complete physical-edge restoration produces the same result but requires
both components. Under equal unit costs, $J_{\mathrm{sel}} = 1$ and 
$J_{\mathrm{full}} = 2$, 
giving the recovery-cost reduction
\begin{equation}
\zeta_{\mathrm{rec}}
=
1-
J_{\mathrm{sel}} / J_{\mathrm{full}}
=
50\%.
\end{equation}
Exhaustive evaluation of the four possible branch--channel group recovery subsets gives $J^\star=1$,
confirming that the greedy solution is globally minimum for this example.
The above results are summarized in Table~\ref{tab:rts24_selective_recovery}. 

Computational times are reported for the selected RTS-24 configuration. All simulations are performed in MATLAB on a laptop equipped with an AMD Ryzen 7 4700U processor and 8 GB RAM. For the selected configuration, screening all 69 branch--channel group faults required 0.267~s in total (3.87~ms per fault including overhead). The recorded per-fault evaluation mean was 2.63~ms (minimum 2.04~ms and maximum 4.76~ms), excluding the remaining overhead. The subsequent selective recovery and exact subset verification required only 0.079~s, yielding a total fault screening and recovery time of approximately 0.35~s. The additional graph-only configuration screening (40.94~s) and rank-verification search (5.88~s) are performed only once to automatically identify a representative study configuration and are not part of the proposed FT-SC analysis. These measurements illustrate inexpensive screening for this selected surrogate network; they do not constitute a complexity guarantee.

\section{Conclusion}\label{sec:conclusion}
This paper has developed a fault-tolerant structural controllability framework for general matrix-weighted networks subject to interaction-component failures. By distinguishing partial channel failures from complete edge removals, the framework characterizes their effects on network controllability. Fault-dependent equitable partitions and layer-specific distance partitions establish controllability bounds under appropriate assumptions, while rank-aware algebraic certificates extend the analysis to general interaction matrices. Building on these results, structural resilience metrics quantify worst-case fault tolerance, and component-criticality analysis and recovery algorithms support selective restoration of controllability. Numerical examples demonstrate the framework's applicability in power networks. Future work will focus on tighter bounds for coupled interactions, scalable fault-tolerance analysis, and optimal recovery under parameter uncertainty.

\bibliographystyle{IEEEtran} 
\bibliography{references}

@article{long2025framework,
	author  = {Hao Long and Yuanchao Si},
	title   = {A New Framework on Controllability of the
	Second-Order Multiagent Systems Under Fixed
	and Switching Topologies},
	journal = {IEEE Transactions on Control of Network Systems},
	volume  = {12},
	number  = {1},
	pages   = {546--557},
	year    = {2025}
}

@article{ding2025target,
	author  = {Jie Ding and Yue Zhuo and Xiaole Hu
	and Yan Zhao and Cong Li and Xiang Li},
	title   = {Target Controllability of Complex Networks
	Based on Greedy Optimization},
	journal = {IEEE Transactions on Control of Network Systems},
	volume  = {12},
	number  = {4},
	pages   = {2630--2641},
	year    = {2025}
}

@article{abbas2020tradeoff,
	author  = {Waseem Abbas and Mudassir Shabbir
	and A. Yasin Yazicioglu and Aqsa Akber},
	title   = {Tradeoff Between Controllability and
	Robustness in Diffusively Coupled Networks},
	journal = {IEEE Transactions on Control of Network Systems},
	volume  = {7},
	number  = {4},
	pages   = {1891--1902},
	year    = {2020}
}

@article{resilient2025dos,
	author  = {Mohammad Mousavian and Hajar Atrianfar},
	title   = {Resilient Event-Triggered Containment
	Control of Multiagent Systems Under
	Asynchronous {DoS} Attacks and Disturbances},
	journal = {IEEE Transactions on Control of Network Systems},
	volume  = {12},
	number  = {1},
	pages   = {85--95},
	year    = {2025}
}

@book{trinh2026matrix,
	title={Matrix-weighted graphs: Theory and Applications},
	author={Trinh, Minh Hoang and Ahn, Hyo-Sung},
	year={2026},
	publisher={Springer}
}

@article{zimmerman2011matpower,
	title={{MATPOWER}: Steady-state operations, planning, and analysis tools for power systems research and education},
	author={Zimmerman, Ray Daniel and Murillo-S{\'a}nchez, Carlos Edmundo and Thomas, Robert John and others},
	journal={IEEE Transactions on Power Systems},
	volume={26},
	number={1},
	pages={12},
	year={2011}
}

@article{zhang2019minimal,
	title={Minimal structural perturbations for controllability of a networked system: Complexities and approximations},
	author={Zhang, Yuan and Zhou, Tong},
	journal={International Journal of Robust and Nonlinear Control},
	volume={29},
	number={12},
	pages={4191--4208},
	year={2019},
	publisher={Wiley Online Library}
}

@INPROCEEDINGS{abbas2023resilient,
	author={Abbas, Waseem},
	booktitle={American Control Conference}, 
	title={Resilient Strong Structural Controllability in Networks using Leaky Forcing in Graphs}, 
	year={2023},
	volume={},
	number={},
	pages={1339-1344},
	doi={10.23919/ACC55779.2023.10155834}
}

@article{zhao2026strong,
	title={On the Strong Structural Controllability of Matrix-Weighted Networks}, 
	author={Lanhao Zhao},
	journal={arXiv preprint arXiv:2607.27852},
	year={2026}
}

@article{lin1974structural,
	author  = {C.-T. Lin},
	title   = {Structural Controllability},
	journal = {IEEE Transactions on Automatic Control},
	volume  = {19},
	number  = {3},
	pages   = {201--208},
	year    = {1974},
	doi     = {10.1109/TAC.1974.1100557}
}

@article{jiajia2021unifying,
  title={A unifying framework for strong structural controllability},
	author={Jia, Jiajia and Van Waarde, Henk J and Trentelman, Harry L and Camlibel, M Kanat},
	journal={IEEE Transactions on Automatic Control},
	volume={66},
	number={1},
	pages={391--398},
	year={2021},
	publisher={IEEE}
}

@inproceedings{chapman2013constrained,
	author    = {A. Chapman and M. Mesbahi},
	title     = {On Strong Structural Controllability of Networked Systems: A Constrained Matching Approach},
	booktitle = {American Control Conference},
	pages     = {6126--6131},
	year      = {2013},
	publisher = {IEEE}
}

@article{zhang2014bounds,
	author  = {S. Zhang and M. Cao and M. K. Camlibel},
	title   = {Upper and Lower Bounds for Controllable Subspaces of Networks of Diffusively Coupled Agents},
	journal = {IEEE Transactions on Automatic Control},
	volume  = {59},
	number  = {3},
	pages   = {745--750},
	year    = {2014}
}

@article{aguilar2015classes,
	author  = {C. O. Aguilar and B. Gharesifard},
	title   = {Graph Controllability Classes for the Laplacian Leader-Follower Dynamics},
	journal = {IEEE Transactions on Automatic Control},
	volume  = {60},
	number  = {6},
	pages   = {1611--1623},
	year    = {2015}
}

@inproceedings{aguilar2016almost,
	author    = {C. O. Aguilar and B. Gharesifard},
	title     = {On Almost Equitable Partitions and Network Controllability},
	booktitle = {American Control Conference},
	pages     = {179--184},
	year      = {2016},
	publisher = {IEEE}
}

@inproceedings{shabbir2019distance,
	author    = {M. Shabbir and W. Abbas and Y. Yaz{\i}c{\i}o{\u{g}}lu},
	title     = {On the Computation of the Distance-Based Lower Bound on Strong Structural Controllability in Networks},
	booktitle = {58th IEEE Conference on Decision and Control},
	pages     = {5468--5473},
	year      = {2019},
	publisher = {IEEE}
}

@inproceedings{yazicioglu2020comparison,
	author    = {Y. Yaz{\i}c{\i}o{\u{g}}lu and M. Shabbir and W. Abbas and X. Koutsoukos},
	title     = {Strong Structural Controllability of Diffusively Coupled Networks: Comparison of Bounds Based on Distances and Zero Forcing},
	booktitle = {59th IEEE Conference on Decision and Control},
	pages     = {566--571},
	year      = {2020},
	publisher = {IEEE}
}

@article{monshizadeh2014zero,
	author  = {N. Monshizadeh and S. Zhang and M. K. Camlibel},
	title   = {Zero Forcing Sets and Controllability of Dynamical Systems Defined on Graphs},
	journal = {IEEE Transactions on Automatic Control},
	volume  = {59},
	number  = {9},
	pages   = {2562--2567},
	year    = {2014},
	doi     = {10.1109/TAC.2014.2308619}
}

@article{trinh2018matrix,
	author  = {M. H. Trinh and C. Van Nguyen and Y.-H. Lim and H.-S. Ahn},
	title   = {Matrix-Weighted Consensus and Its Applications},
	journal = {Automatica},
	volume  = {89},
	pages   = {415--419},
	year    = {2018},
	doi     = {10.1016/j.automatica.2017.12.024}
}

@article{pan2020matrix,
	author  = {L. Pan and H. Shao and M. Mesbahi and Y. Xi and D. Li},
	title   = {On the Controllability of Matrix-Weighted Networks},
	journal = {IEEE Control Systems Letters},
	volume  = {4},
	number  = {3},
	pages   = {572--577},
	year    = {2020},
	doi     = {10.1109/LCSYS.2020.2971705}
}

@article{pan2021matrixconsensus,
    title={Consensus on matrix-weighted switching networks},
	author={Pan, Lulu and Shao, Haibin and Mesbahi, Mehran and Xi, Yugeng and Li, Dewei},
	journal={IEEE Transactions on Automatic Control},
	volume={66},
	number={12},
	pages={5990--5996},
	year={2021},
	publisher={IEEE}
}

@article{rahimian2013failures,
	author  = {M. A. Rahimian and A. G. Aghdam},
	title   = {Structural Controllability of Multi-Agent Networks: Robustness against Simultaneous Failures},
	journal = {Automatica},
	volume  = {49},
	number  = {11},
	pages   = {3149--3157},
	year    = {2013},
	doi     = {10.1016/j.automatica.2013.07.009}
}

@article{mousavi2021perturbations,
	author  = {S. S. Mousavi and M. Haeri and M. Mesbahi},
	title   = {Strong Structural Controllability of Networks under Time-Invariant and Time-Varying Topological Perturbations},
	journal = {IEEE Transactions on Automatic Control},
	volume  = {66},
	number  = {3},
	pages   = {1375--1382},
	year    = {2021},
	doi     = {10.1109/TAC.2020.2988341}
}

@inproceedings{guo2022actuator,
	title={Actuator placement for structural controllability beyond strong connectivity and towards robustness},
	author={Guo, Baiwei and Karaca, Orcun and Azhdari, Sepide and Kamgarpour, Maryam and Ferrari-Trecate, Giancarlo},
	booktitle={60th IEEE Conference on Decision and Control},
	pages={5294--5299},
	year={2021},
	organization={IEEE}
}

@article{peng2019stability,
	author  = {Q. Peng and Q. Jiang and Y. Yang and T. Liu and H. Wang and F. Blaabjerg},
	title   = {On the Stability of Power Electronics-Dominated Systems: Challenges and Potential Solutions},
	journal = {IEEE Transactions on Industry Applications},
	volume  = {55},
	number  = {6},
	pages   = {7657--7670},
	year    = {2019},
	doi     = {10.1109/TIA.2019.2936788}
}


\end{document}